\documentclass[aps,prx,reprint,superscriptaddress,longbibliography]{revtex4-2}

\usepackage{amsmath,amssymb}
\usepackage{mathtools}
\usepackage{graphicx}
\usepackage{microtype}
\usepackage{xcolor}
\usepackage[normalem]{ulem}
\usepackage[colorlinks=true,citecolor=blue,linkcolor=magenta,urlcolor=magenta]{hyperref}

\graphicspath{{figures/}}

\newtheorem{theorem}{Theorem}

\newcommand{\norm}[1]{\left\lVert #1\right\rVert}
\newcommand{\abs}[1]{\left|#1\right|}
\begin{document}

\title{Multitaper spectral analysis for tensor networks}
\author{David Raveh}
\email{david.raveh@lanl.gov}
\affiliation{Los Alamos National Laboratory, Theoretical Division, Los Alamos, NM, USA}
\affiliation{Department of Physics and Astronomy, Rutgers University, Piscataway, NJ 08854-8019, USA}
\author{Lukasz Cincio}
\affiliation{Los Alamos National Laboratory, Theoretical Division, Los Alamos, NM, USA}
\author{Andrew Sornborger}
\affiliation{Los Alamos National Laboratory, Computing and Artificial Intelligence Division, Los Alamos, NM, USA}
\date{December 15, 2026}

\begin{abstract}
\noindent
Multitaper spectral analysis (MSA) reduces the variance of a noisy signal's estimated power spectrum by averaging spectral power estimates from several well-concentrated tapers applied to the same record.
For a finite record of length $N$, the discrete prolate spheroidal sequences (DPSSs) form a family in which each taper achieves optimal spectral concentration in the band $[-W,W]$ subject to orthogonality to all preceding tapers.
Storing each taper as a vector requires $N$ amplitudes; however, for signals represented as tensor networks, storing all $N$ amplitudes can be prohibitively expensive.
In this work, we construct the full multitaper family as tensor networks, enabling MSA for signals represented as tensor networks. We prove that a matrix product state of bond dimension $\chi=O(NW+\log(1/\epsilon))$ suffices to approximate each taper in the multitaper family to error $\epsilon$.

\end{abstract}

\maketitle

\section{Introduction}
\label{sec:introduction}
\noindent
A familiar way to estimate the power spectrum of a noisy signal is to average spectra from independent records. However, when each record comes from a stochastic simulation, obtaining a new independent record requires another expensive run. Thomson's multitaper spectral analysis (MSA) reduces this cost by instead averaging over orthogonal tapers applied to a single record~\cite{thomson1982spectrum}. A \emph{taper} weights the signal samples before the Fourier transform to mitigate spectral leakage caused by the finite record length.

Discrete prolate spheroidal sequences (DPSSs), developed in the theory of spectral concentration~\cite{slepian1961prolate,landau1961prolate,landau1962prolate,slepian1964prolate,slepian1978prolate}, are particularly suited to this task. For a record of $N$ equally spaced samples, the leading DPSS tapers concentrate their Fourier power in the band $[-W,W]$, where $W$ is the half-bandwidth in cycles per sample.
For a Gaussian signal with a locally flat spectrum, orthogonal tapers produce approximately independent spectral estimates.
Averaging the powers from the first $K\lesssim 2NW$ tapers therefore reduces the variance by roughly a factor of $K$, much like averaging $K$ independent records~\cite{thomson1982spectrum,karnik2022thomson}. MSA has found applications across a wide range of fields, including seismology~\cite{park1987multitaper}, spectral sensing~\cite{haykin2009spectrum}, and brain imaging~\cite{mitra1999analysis,sornborger2012multivariate}.

\begin{figure*}[t]
    \centering
    \includegraphics[width=\textwidth]{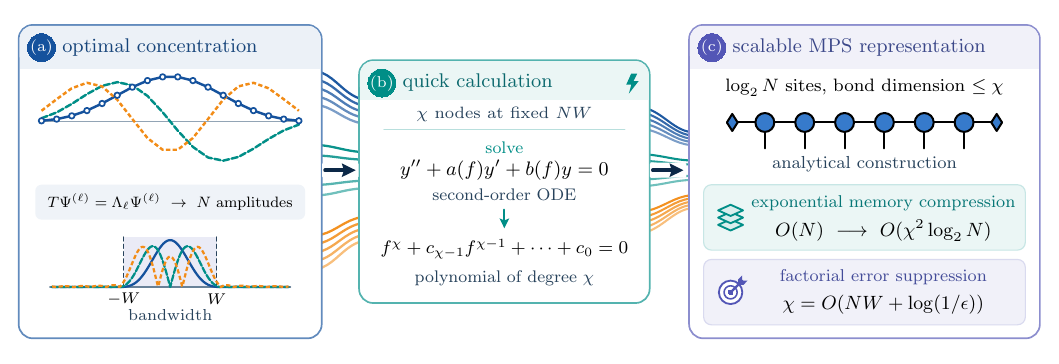}
    \caption{Overview of the result.  (a) Blue, teal, and orange show the tapers of orders $\ell=0,1,2$, respectively, and their Fourier magnitudes. The standard
    construction obtains a frequency-concentrated, length-$N$ DPSS by solving an $N\times N$
    tridiagonal eigenproblem and produces $N$ amplitudes, making the
    calculation and storage increasingly expensive as $N$ grows.
    (b) The frequency profile of a taper can be obtained by solving a scalar differential eigenproblem. Its moments determine a Gaussian rule with $\chi$ nodes. The numerical precision needed to compute the moments depends on the taper order and the desired accuracy. (c) On a grid of $N=2^n$ points, the resulting efficient real matrix product state representation of the taper has just one site per binary digit and bond dimension at most $\chi$, resulting in an exponential memory compression and factorial error suppression.}
    \label{fig:premise}

\end{figure*}

Our goal is to compute the DPSS tapers directly in tensor-network form so that we can apply MSA to a compressed signal. For a record of length $N$ and half-bandwidth $0<W<1/2$, these tapers are the
eigenvectors of the finite sinc matrix \cite{slepian1978prolate}
\begin{equation}
    C_{jk}
    =
    \frac{\sin[2\pi W(j-k)]}{\pi(j-k)},
    \qquad
    j,k=0,\ldots,N-1,
    \label{eq:C}
\end{equation}
where the diagonal is understood by continuity.  We denote the DPSS of
order $\ell$ by $\psi^{(\ell)}$, ordered by decreasing concentration eigenvalue (as the spectrum is non-degenerate),
\begin{equation}
    C\psi^{(\ell)}
    =
    \lambda_{\ell}\psi^{(\ell)},
    \qquad
    \lambda_0>\lambda_1>\cdots>\lambda_{N-1}>0.
    \label{eq:DPSS-eigen}
\end{equation}

Directly diagonalizing the dense matrix $C$ is unnecessary.  Slepian
showed that $C$ commutes with the real symmetric tridiagonal matrix
$T$, whose nonzero entries are \cite{slepian1978prolate}
\begin{equation}
\begin{aligned}
    T_{jj}
    &=
    \left(j-\frac{N-1}{2}\right)^2\cos(2\pi W),
    \\
    T_{j,j+1}=T_{j+1,j}
    &=
    \frac{(j+1)(N-j-1)}{2},
\end{aligned}
\label{eq:commuting-T}
\end{equation}
for $j=0,\ldots,N-1$ in the first line and
$j=0,\ldots,N-2$ in the second.  The two matrices therefore share
the DPSS eigenvectors,
$T\psi^{(\ell)}=\Lambda_{\ell}\psi^{(\ell)}$.
A tridiagonal eigensolver exploits this structure, yet returning $K$ tapers as ordinary vectors still requires writing $NK$ amplitudes. At fixed time-bandwidth product $NW$, refining the sampling grid lengthens each taper vector while the number of well-concentrated tapers remains roughly constant.

Kristjuhan and Berry~\cite{kristjuhan2026quantum} obtained a matrix product state (MPS) for the principal DPSS by compressing its dense vector using singular-value decomposition. This approach is limited to values of $N$ for which all $N$ amplitudes fit in memory. Raveh et al.~\cite{raveh2026scalable} overcame this storage limitation for the principal taper by representing the tridiagonal matrix $T$ as a matrix product operator and applying the numerical density-matrix renormalization group algorithm directly to that operator. Here we extend the MPS representation of Ref.~\cite{raveh2026scalable} to the full multitaper family. Our analytical construction gives rigorous error bounds that hold uniformly across the family.

Since a record of length $N$ has a natural frequency resolution of $1/N$,
the passband $[-W,W]$ contains approximately $2NW$ resolvable Fourier modes.
At fixed $NW$, increasing $N$ therefore amounts to sampling essentially the
same information more finely. This suggests that the intrinsic complexity
of representing a taper should be governed by the time--bandwidth product
$NW$. Our construction confirms this intuition.

The parameter that controls the construction is
\begin{equation}
    \Gamma=\pi NW.
    \label{eq:Gamma}
\end{equation}
We consider such an MPS construction for the full multitaper family, with taper indices
\begin{equation}
    \ell=0,\ldots,L-1,
    \qquad
    L=\max\{1,\lfloor2NW\rfloor\}.
    \label{eq:multitaper-range}
\end{equation}
The MPS construction can be summarized as follows. The discrete prolate spheroidal wave function (DPSWF)
of the $\ell$th taper has $\ell$
passband zeros, and factoring them into a degree-$\ell$ polynomial $P_{\ell}$
leaves an even, positive quotient, which defines a probability
measure.  For $\ell=0$, the polynomial is simply $P_0=1$.  The first
$2\chi$ moments of this measure determine a $\chi$-node Gaussian
quadrature rule \cite{golub1969calculation,gautschi2004orthogonal}.  Its nodes and weights produce a short sum of
sine or cosine modes, and that sum has an exact
MPS representation of bond dimension at most $\chi$. These steps are explained in detail in Sec. \ref{sec:construction}.

\begin{theorem}\label{thm:mps-rank}
Each normalized taper $\Psi^{(\ell)}$ in the multitaper family~\eqref{eq:multitaper-range}
admits an explicitly constructible, normalized MPS, $\Psi^{(\ell)}_\chi$, satisfying
\begin{equation}
    \norm{
        \Psi^{(\ell)}
        -
        \Psi^{(\ell)}_\chi
    }
    \leq
    \epsilon
    \label{eq:normalized-accuracy}
\end{equation}
for any $0<\epsilon\leq1/2$, with sufficient bond dimension
\begin{equation}
    \chi
    =
    O\left(
        NW+\log\frac{1}{\epsilon}
    \right).
    \label{eq:rank-scaling}
\end{equation}
\end{theorem}

The construction is most transparent for $N=2^n$.  Other sequence
lengths are handled by zero padding and a bond-dimension-two threshold
mask, which changes the final bond dimension by at most a constant
factor; see Appendix~\ref{app:padding}.  At fixed time-bandwidth
product, Eq.~\eqref{eq:rank-scaling} becomes
\begin{equation}
    \chi
    =
    O\left(
        \log\frac{1}{\epsilon}
    \right)
    \qquad
    (NW\text{ fixed}).
    \label{eq:fixedNW}
\end{equation}
Thus the number of MPS sites grows as $\log_2N$, but the bond
dimension required at fixed accuracy does not grow with $N$.

\begin{figure*}[t]
    \centering
    \includegraphics[width=\textwidth]{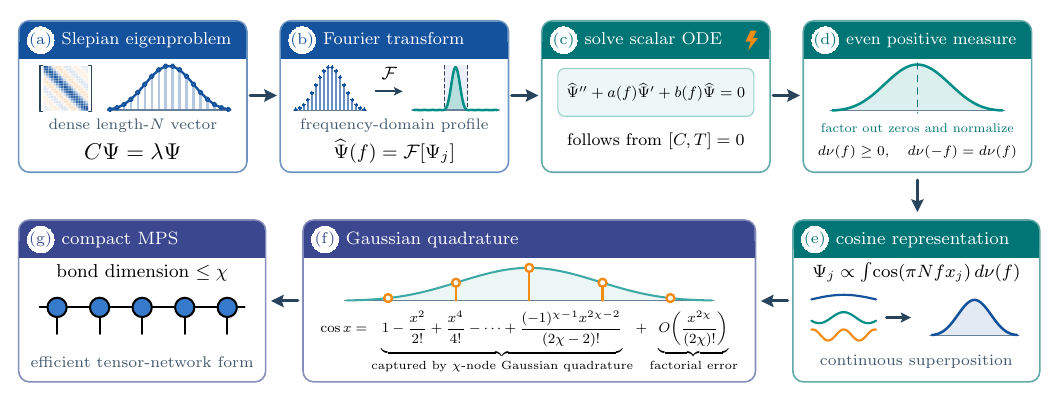}
    \caption{From the Slepian eigenproblem to a compact MPS.
    The concentration matrix $C$ in (a) and the commuting tridiagonal matrix $T$ share the same eigenvectors.
    Taking the centered Fourier transform of $T\Psi^{(\ell)}=\Lambda_\ell\Psi^{(\ell)}$ gives the scalar
    differential equation~\eqref{eq:DPSWF-ODE} for the frequency-domain profile.
    Factoring out its passband zeros gives the even, positive measure in Eq.~\eqref{eq:nu-k}.
    Equation~\eqref{eq:multitaper-representation} expresses the taper as a continuous
    superposition of trigonometric modes. Gaussian quadrature~\eqref{eq:quadrature-general}
    replaces the integral by the weighted sum in Eq.~\eqref{eq:multitaper-quadrature},
    which has an exact MPS representation of bond dimension at most $\chi$.
    For the principal taper shown in the cosine expansion, the error is suppressed factorially in $\chi$.}
    \label{fig:approach}
\end{figure*}

The paper is organized as follows. Section~\ref{sec:construction} develops the MPS
construction. Section~\ref{sec:error-main} derives its error bound
and tests the bounds numerically.
Section~\ref{sec:application} shows how this construction enables multitaper spectral analysis of signals represented as tensor networks on a grid of $N=2^{50}$ points.

\section{Analytical construction}
\label{sec:construction}

Several works have used the analytic structure of a function to
represent its values on a binary grid as a tensor network. Lindsey
used polynomial interpolation on successively finer grids~\cite{lindsey2023multiscale},
while Rodr\'iguez-Aldavero et al.\ constructed the tensors from an
orthogonal-polynomial expansion~\cite{rodriguez2027approximation}. The closest
precedent for our construction is the work of Endo and
Takahashi~\cite{endo2026direct}, who used double-exponential quadrature
to replace Laplace and Gaussian transform integrals by weighted sums.
We follow the same idea for the DPSS, using Gaussian quadrature to
approximate the frequency integral that gives the taper amplitudes.
Continuous prolate spheroidal functions have also been used to choose
quadrature nodes and weights for integrating bandlimited
functions~\cite{xiao2001prolate,osipov2014evaluation}. Here we use the
weighted Fourier modes from the quadrature to build an MPS for the discrete
taper itself, so that one tensor network represents all $N$ amplitudes.

Our starting point is the frequency profile of a single taper. To obtain the profile, we solve a scalar differential equation.  We then factor its passband zeros so that the
remaining profile defines an even, positive measure.  Gaussian
quadrature replaces the resulting integral by a short trigonometric
sum, which is converted exactly into an MPS. This workflow is illustrated in Fig. \ref{fig:approach}.

\subsection{Frequency-domain profile}
\label{sec:DPSWF}

Choose the DPSS of order $\ell$ to be real, and denote its centered finite
Fourier transform by
\begin{equation}
    \widehat{\Psi}^{(\ell)}(f)
    =
    \sum_{j=0}^{N-1}
    \Psi_j^{(\ell)}
    e^{-2\pi i[j-(N-1)/2]f}.
    \label{eq:psihat}
\end{equation}
This is a finite trigonometric polynomial in the continuous variable
$f$.  Although Eq.~\eqref{eq:psihat} appears to require all $N$
amplitudes, the same function can instead be found from a scalar
differential eigenproblem.

The functions $\widehat{\Psi}^{(\ell)}(f)$ obtained from the finite DPSSs are
the discrete prolate spheroidal wave functions (DPSWFs)
\cite{slepian1978prolate}. Their second-order differential
equation follows directly from the commuting tridiagonal problem in
Eq.~\eqref{eq:commuting-T}: taking the centered Fourier transform of
$T\Psi^{(\ell)}=\Lambda_{\ell}\Psi^{(\ell)}$ converts powers of
$j-(N-1)/2$ into derivatives with respect to $f$ and the neighboring
entries into trigonometric factors. The resulting equation is
\begin{multline}
    \frac{d}{df}
    \left[
        \left(
            \cos 2\pi f-\cos 2\pi W
        \right)
        \frac{d\widehat{\Psi}^{(\ell)}}{df}
    \right]
    \\
    +
    \left[
        \pi^2(N^2-1)\cos 2\pi f-4\pi^2\Lambda_{\ell}
    \right]
    \widehat{\Psi}^{(\ell)}
    =
    0,
    \label{eq:DPSWF-ODE}
\end{multline}
where $\Lambda_{\ell}$ is the corresponding eigenvalue of
the tridiagonal matrix $T$ \cite{slepian1978prolate}.
For
our purposes, it provides direct access to the same frequency-domain
profile that would otherwise be obtained from Eq.~\eqref{eq:psihat},
without constructing an $N$-component vector. After multiplication
by the constant phase $i^{\ell}$, the $\ell$th solution is real, has parity
$(-1)^{\ell}$, and has exactly $\ell$ zeros in the open passband $(-W,W)$
\cite{slepian1978prolate}.

\subsection{Positive-measure representation}
\label{sec:measure}

Denote the passband zeros by
\begin{equation}
    -W<f_1^{(\ell)}<\cdots<f_{\ell}^{(\ell)}<W,
\end{equation}
and collect them in the dimensionless polynomial
\begin{equation}
    P_{\ell}(f)
    =
    \prod_{r=1}^{\ell}
    \frac{f-f_r^{(\ell)}}{W}.
    \label{eq:Pk}
\end{equation}
For $\ell=0$, this is the empty product $P_0=1$.  Define
\begin{equation}
    H_{\ell}(f)
    =
    \frac{i^{\ell}\widehat{\Psi}^{(\ell)}(f)}{P_{\ell}(f)},
    \label{eq:H-k-main}
\end{equation}
where the values at the roots are understood by continuity.  The
numerator and denominator have the same zeros and parity.  Thus,
after fixing the overall sign of the DPSS, $H_{\ell}$ is smooth, even, and
positive on the passband.

The sole purpose of $P_{\ell}$ is to move all sign changes of the DPSWF
into an explicit polynomial.  The remaining positive function can
then be normalized as the probability measure
\begin{equation}
    d\nu_{\ell}(f)
    =
    \frac{H_{\ell}(f)\,df}
    {\displaystyle\int_{-W}^{W}H_{\ell}(f')\,df'}.
    \label{eq:nu-k}
\end{equation}
There is no additional operation for $\ell=0$: because $P_0=1$, the
nodeless profile itself supplies the measure.

To express the taper amplitudes as integrals against $d\nu_\ell$, we write the sinc kernel in Fourier form,
\begin{equation}
    C_{jk}
    =
    \int_{-W}^{W}
    e^{2\pi i(j-k)f}\,df,
    \label{eq:Cfourier}
\end{equation}
and introduce the centered coordinate
\begin{equation}
    x_j
    =
    \frac{2j-(N-1)}{N}.
    \label{eq:x}
\end{equation}
Letting $\psi^{(\ell)}(x_j)=\psi^{(\ell)}_j$, the DPSS eigenvalue equation
\eqref{eq:DPSS-eigen} gives
\begin{equation}
    \psi^{(\ell)}(x)
    =
    (-i)^{\ell}
    \int_{-W}^{W}
    P_{\ell}(f)
    e^{i\pi Nfx}
    \,d\nu_{\ell}(f).
    \label{eq:multitaper-representation}
\end{equation}
At the grid points, $\psi^{(\ell)}(x_j)$ is proportional to
$\Psi_j^{(\ell)}$; the constant of proportionality is derived in
the introduction to Appendix~\ref{app:error}.

Although Eq.~\eqref{eq:multitaper-representation} is written with a
complex exponential, its value is real.  Evenness of $H_{\ell}$ makes
$d\nu_{\ell}$ symmetric, while $P_{\ell}(-f)=(-1)^{\ell}P_{\ell}(f)$.  Pairing the
frequencies $f$ and $-f$ therefore gives
\begin{multline}
    (-i)^{\ell}P_{\ell}(f)
    \left[e^{i\pi Nfx}+(-1)^{\ell}e^{-i\pi Nfx}\right]
    \\
    =
    2P_{\ell}(f)
    \cos\left(\pi Nfx-\frac{\ell\pi}{2}\right).
    \label{eq:real-frequency-pair}
\end{multline}
Thus an even-$\ell$ taper is assembled from cosine modes and an odd-$\ell$
taper from sine modes, up to an overall real sign.

\subsection{Gaussian quadrature approximation}
\label{sec:quadrature}

Equation~\eqref{eq:multitaper-representation} reduces the problem to
approximating an integral against an even, positive measure.  We apply a
$\chi$-node Gaussian rule \cite{golub1969calculation,gautschi2004orthogonal}  directly on $[-W,W]$,
\begin{equation}
    \int_{-W}^{W}F(f)\,d\nu_{\ell}(f)
    \approx
    \sum_{a=1}^{\chi}A_aF(f_a).
    \label{eq:quadrature-general}
\end{equation}
The nodes and weights are chosen so that every polynomial of degree
at most $2\chi-1$ is integrated exactly,
\begin{equation}
    \int_{-W}^{W}p(f)\,d\nu_{\ell}(f)
    =
    \sum_{a=1}^{\chi}A_ap(f_a),
    \qquad
    \deg p\leq2\chi-1.
    \label{eq:gauss-exact}
\end{equation}
Equivalently, the rule reproduces the first $2\chi$ moments
\begin{equation}
    \mu_r
    =
    \int_{-W}^{W}f^r\,d\nu_{\ell}(f),
    \qquad
    r=0,\ldots,2\chi-1.
    \label{eq:moments}
\end{equation}
These moments determine the nodes and weights by
providing the polynomial inner products needed to
orthogonalize degrees $0,\ldots,\chi-1$ and to
determine the corresponding three-term recurrence.
The recurrence coefficients form a $\chi\times\chi$
Jacobi matrix whose eigenvalues are the Gaussian
nodes, while the squared first components of its
normalized eigenvectors are the positive weights
\cite{golub1969calculation,gautschi2004orthogonal}.
Thus the quadrature data are obtained from
$2\chi$ scalar moments, without constructing
the length-$N$ DPSS.

Applying the resulting rule to Eq.~\eqref{eq:multitaper-representation}
gives
\begin{equation}
    \psi_\chi^{(\ell)}(x)
    =
    (-i)^{\ell}
    \sum_{a=1}^{\chi}
    A_aP_{\ell}(f_a)
    e^{i\pi Nf_ax}.
    \label{eq:multitaper-quadrature}
\end{equation}
We take $\chi>\ell$ to ensure that the sampled quadrature
vector $\psi_\chi^{(\ell)}$ is nonzero and can therefore
be normalized.
Because $d\nu_{\ell}$ is even, its nonzero nodes occur in pairs $\pm f_a$
with equal weights.  Applying Eq.~\eqref{eq:real-frequency-pair} to
each pair converts Eq.~\eqref{eq:multitaper-quadrature} into an
explicitly real sum containing at most $\lfloor\chi/2\rfloor$
nonconstant sine or cosine modes, together with a possible constant
mode at $f=0$.

Section~\ref{sec:error-main} states the normalized error bound, and
Appendix~\ref{app:error} provides its complete derivation.

\subsection{MPS construction}
\label{sec:MPS}

The $\chi$-node Gaussian quadrature rule reduces each taper to a linear combination of sines and cosines in the variable $x_j$.  Each sample index $j$ can then be represented
by $n$ binary variables,
\begin{equation}
    j
    =
    \sum_{s=0}^{n-1}
    b_s2^{n-1-s},
    \qquad
    b_s\in\{0,1\}.
    \label{eq:binary}
\end{equation}
Here and throughout, $s$ labels binary positions from
the most significant bit ($s=0$) to the least significant bit.
An MPS represents the amplitude associated with a bit string as
\begin{equation}
    \psi_{b_0\cdots b_{n-1}}
    =
    v_L
    M_0^{(b_0)}
    M_1^{(b_1)}
    \cdots
    M_{n-1}^{(b_{n-1})}
    v_R.
    \label{eq:MPS-general}
\end{equation}
The dimensions of the internal matrix indices define the bond
dimension.

The centered coordinate, $x_j$, is a sum of terms that depend on one
bit at a time.  Consequently, a complex exponential,
$e^{i\alpha x_j}$, factorizes into bond-dimension-one local factors.
Pairing the symmetric quadrature nodes as in
Eq.~\eqref{eq:real-frequency-pair} converts these complex factors into
real sine or cosine modes, each with an exact real MPS representation
of bond dimension two.  The explicit real tensors are given in
Appendix~\ref{app:MPSdetails}.

Taking a direct sum of the bond-two representations associated with
the paired nodes in Eq.~\eqref{eq:multitaper-quadrature}, plus a
bond-one constant block when needed, gives an MPS of bond dimension at
most $\chi$.  In particular, evenness of $H_{\ell}$ ensures that the nodes
can be paired and the final MPS tensors can be chosen entirely real.
Given exact nodes and weights, these tensors reproduce the quadrature sum exactly. The analytical error thus comes solely from replacing the passband integral by a finite sum. We considered here $N=2^n$; arbitrary sequence lengths are treated in
Appendix~\ref{app:padding}.

\section{Error analysis}
\label{sec:error-main}

The construction in Sec.~\ref{sec:construction} is useful
only if a modest bond dimension accurately represents the normalized
DPSS.  We establish the accuracy claim in Theorem~\ref{thm:mps-rank}
through a bound that makes the dependence on $\chi$, $NW$, and the
taper order, $\ell$, explicit.  We then compare the bound with numerical
errors, testing convergence in $\chi$ and the predicted independence
from $N$ at fixed $NW$.

\subsection{Analytical error bounds}
\label{sec:error-bounds}

\begin{figure}[t]
    \centering
    \includegraphics[width=\columnwidth]{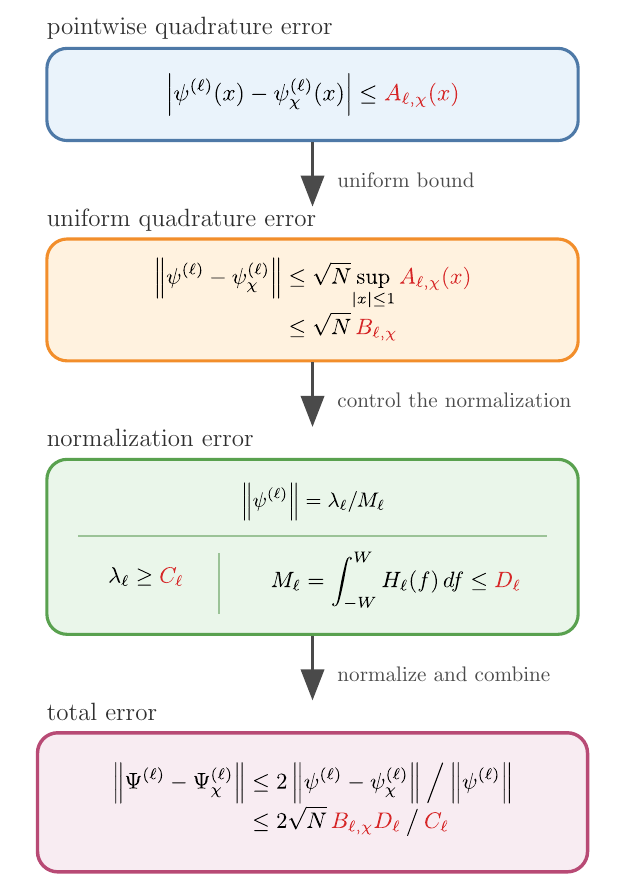}
    \caption{Structure of the normalized-error proof. The red symbols $A_{\ell,\chi}(x)$, $B_{\ell,\chi}$, and $D_\ell$
    denote the right-hand sides of Eqs.~\eqref{eq:multitaper-pointwise-x-main}, \eqref{eq:multitaper-uniform-main}, and \eqref{eq:measure-normalization-main}, respectively.
    The lower bound $C_\ell$ on $\lambda_\ell$ is $1/2$ for $2NW\geq1$ and $8\Gamma/\pi^3$ otherwise.
    Appendix~\ref{app:error} proves each step.}
    \label{fig:error-flow}
\end{figure}

In the analytical construction, the quadrature acts on the unnormalized state $\psi^{(\ell)}$, whereas Theorem~\ref{thm:mps-rank} concerns unit-normalized vectors.  The error analysis must
therefore control both the quadrature error and the normalization of
the exact shape.  Figure~\ref{fig:error-flow} summarizes this logic.

The proof reduces the normalized error to three bounds.  First, a
uniform pointwise estimate controls the error of the sampled vector.
Second, exact reconstruction gives
$\norm{\psi^{(\ell)}}=\lambda_\ell/M_\ell$, so the denominator is
controlled by an upper bound on $M_\ell$ and a lower bound on
$\lambda_\ell$.  Once these three estimates are available, they can
be substituted into the standard normalization inequality.  We state
each bound here and derive it in the corresponding subsection of
Appendix~\ref{app:error}.

\noindent\textit{Quadrature error.---}
Set $m=2\chi-\ell\geq1$.  Polynomial exactness of the $\chi$-node
Gaussian rule first gives, for $\abs{x}\leq1$,
\begin{equation}
    \abs{\psi^{(\ell)}(x)-\psi_\chi^{(\ell)}(x)}
    \leq
    2^{\ell+1}e^{\Gamma\abs{x}}
    \frac{(\Gamma\abs{x})^m}{m!}.
    \label{eq:multitaper-pointwise-x-main}
\end{equation}
Taking the supremum yields the uniform bound
\begin{equation}
    \sup_{\abs{x}\leq1}
    \abs{\psi^{(\ell)}(x)-\psi_\chi^{(\ell)}(x)}
    \leq
    2^{\ell+1}e^\Gamma\frac{\Gamma^m}{m!}.
    \label{eq:multitaper-uniform-main}
\end{equation}
Consequently,
\begin{equation}
    \norm{\psi^{(\ell)}-\psi_\chi^{(\ell)}}
    \leq
    2^{\ell+1}\sqrt N e^\Gamma\frac{\Gamma^m}{m!}.
    \label{eq:multitaper-vector-main}
\end{equation}
The factorial, $m!$, is the quantitative form of the polynomial
exactness described above.  Appendix~\ref{app:quadrature-bound}
derives the pointwise estimate in
Eq.~\eqref{eq:multitaper-pointwise-x-main}; taking its supremum and
sampling as in Eq.~\eqref{eq:sampled-error-reduction-app} gives
Eq.~\eqref{eq:multitaper-vector-main}.

\noindent\textit{Measure normalization.---}
Exact reconstruction of the DPSS from its passband profile gives
\begin{equation}
    \norm{\psi^{(\ell)}}
    =
    \frac{\lambda_\ell}{M_\ell},
    \qquad
    M_\ell
    =
    \int_{-W}^{W}H_\ell(f)\,df.
    \label{eq:shape-normalization-main}
\end{equation}
The required upper bound on the measure normalization is
\begin{equation}
    M_\ell
    \leq
    2W\frac{\Gamma^\ell}{\ell!}
    \sqrt{\frac{N}{2\ell+1}}.
    \label{eq:measure-normalization-main}
\end{equation}
Its derivation is given in Appendix~\ref{app:measure-bound}.

\begin{figure*}[t!]
    \centering
    \includegraphics[width=\textwidth]{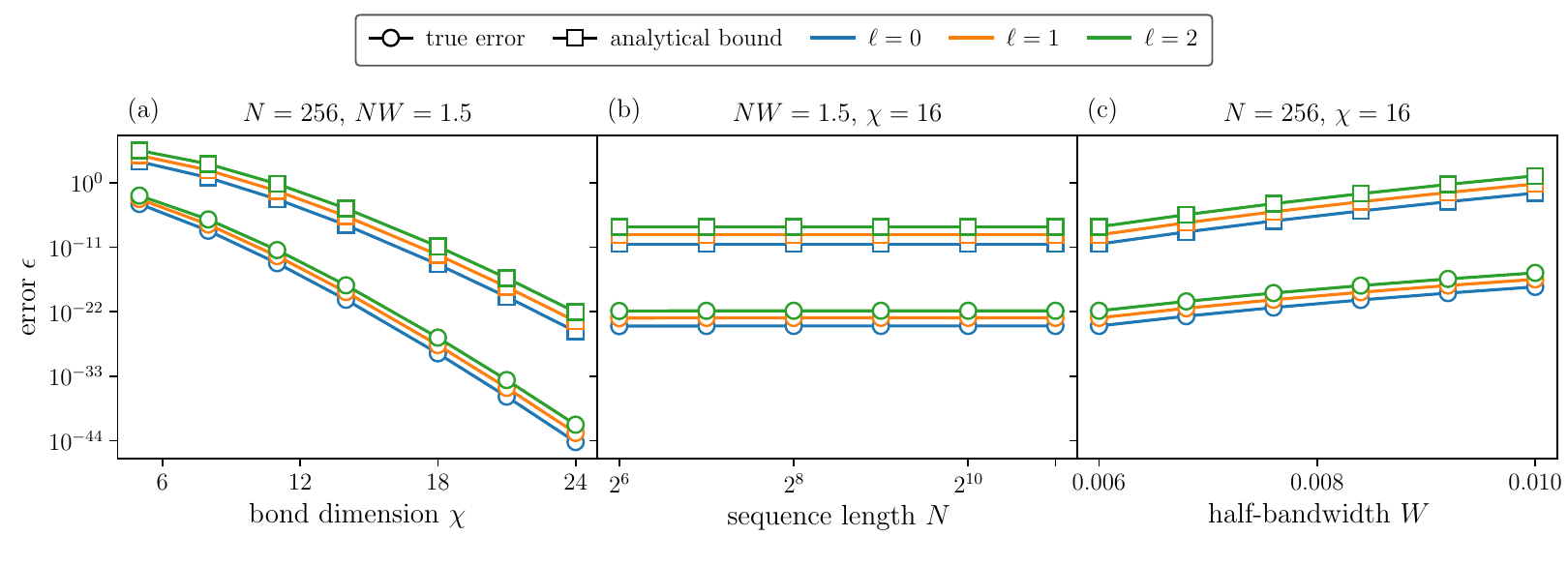}
    \caption{MPS error for the DPSSs $\ell=0,1,2$, defined as
    $\epsilon=\norm{\Psi^{(\ell)}-\Psi_\chi^{(\ell)}}$.
    Circles show the measured error, squares show the
    analytical bound in Eq.~\eqref{eq:unified-low-order-main}, and
    color denotes the taper index $\ell$. (a) Increasing $\chi$ at
    fixed $N=256$ and $NW=1.5$
    gives factorial convergence, with slower convergence for larger
    $\ell$ because the effective order is $2\chi-\ell$.  Both the measured
    error and the analytical bound are shown through $\chi=24$.
    All displayed errors and bounds were evaluated using 70-decimal-digit
    arithmetic.  (b) At fixed $NW=1.5$ and $\chi=16$, the measured error is
    essentially independent of $N$.  (c) At fixed $N=256$ and
    $\chi=16$, the problem becomes more difficult as $W$ and hence
    $NW$ increase (we note, however, that increased error, $\epsilon$, as $W$ increases can be compensated with increased $\chi$).  All bandwidth points satisfy $2NW>1$; the plotted
    range $1.5\leq NW\leq2.5$ keeps all three tapers in the multitaper
    family.  Although the analytical bound substantially
    overestimates the measured error, it captures how the error scales
    with $\chi$, $N$, and $NW$ over the ranges shown.}
    \label{fig:numerics}
\end{figure*}

\noindent\textit{Concentration eigenvalue.---}
Appendix~\ref{app:eigenvalue-bound} proves the two bounds required for
the multitaper family.  When $2NW\geq1$, every taper in
Eq.~\eqref{eq:multitaper-range} satisfies
$\lambda_\ell\geq1/2$ \cite{zhu2017approximating,karnik2021improved}.  When
$2NW<1$, the family contains only $\ell=0$, and
$\lambda_0\geq8\Gamma/\pi^3$.

\noindent\textit{Normalized-state error.---}
All three ingredients are now available.  For $2NW\geq1$, the
normalization inequality gives
\begin{align}
    \norm{\Psi^{(\ell)}-\Psi_\chi^{(\ell)}}
    &\leq
    2\frac{
        \norm{\psi^{(\ell)}-\psi_\chi^{(\ell)}}
    }{
        \norm{\psi^{(\ell)}}
    }
    \notag\\
    &\leq
    \frac{2\sqrt N M_\ell}{\lambda_\ell}
    \sup_{\abs{x}\leq1}
    \abs{\psi^{(\ell)}(x)-\psi_\chi^{(\ell)}(x)}
    \notag\\
    &\leq
    \dfrac{
        2^{\ell+4}e^\Gamma\Gamma^{2\chi+1}
    }{
        \pi\ell!\sqrt{2\ell+1}(2\chi-\ell)!
    }.
    \label{eq:unified-low-order-main}
\end{align}
For $2NW<1$, the same substitution with $\ell=0$ gives
\begin{equation}
    \norm{\Psi^{(0)}-\Psi_\chi^{(0)}}
    \leq
    \pi^2e^\Gamma\frac{\Gamma^{2\chi}}{(2\chi)!}.
    \label{eq:principal-small-gamma-main}
\end{equation}
For all tapers in the multitaper family, $\ell=O(NW)$.  Stirling's inequality
applied to Eq.~\eqref{eq:unified-low-order-main} then gives the
sufficient bond-dimension scaling
\begin{equation}
    \chi
    =
    O\left(
        NW+\log\frac{1}{\epsilon}
    \right).
    \label{eq:multitaper-scaling}
\end{equation}
Thus all tapers in the multitaper family have
explicit MPS approximations whose bond dimension is independent of
$N$ at fixed time-bandwidth product and target accuracy.

\subsection{Numerical validation}
\label{sec:numerics}

We numerically compare the finite-$N$ MPS construction with the exact
DPSSs for $\ell=0,1,2$, as well as with the analytical bound in
Eq.~\eqref{eq:unified-low-order-main}.  Figure~\ref{fig:numerics}
shows the dependence of the normalized error on the MPS bond
dimension $\chi$, the sequence length $N$, and the half-bandwidth
$W$.

The general numerical construction solves the scalar DPSWF
eigenproblem, factors its passband roots to obtain $H_{\ell}$, evaluates
the moments of $d\nu_{\ell}$, and forms the corresponding
$\chi\times\chi$ Jacobi matrix.  Its eigenpairs give the Gaussian
nodes and weights used in the MPS.  Appendix~\ref{app:construction}
describes these steps in detail.

For every taper, the true error decreases rapidly with $\chi$, while
larger $\ell$ requires a larger bond dimension at the same accuracy.
The nearly horizontal curves in Fig.~\ref{fig:numerics}(b) directly
support the prediction that the bond dimension is controlled by
$NW$, rather than by the number of samples.  The bandwidth sweep in
Fig.~\ref{fig:numerics}(c) shows the complementary effect: increasing
$NW$ at fixed $N$ increases both the measured error and the
analytical bound.

\begin{figure*}[t]
\centering
\includegraphics[width=\textwidth]{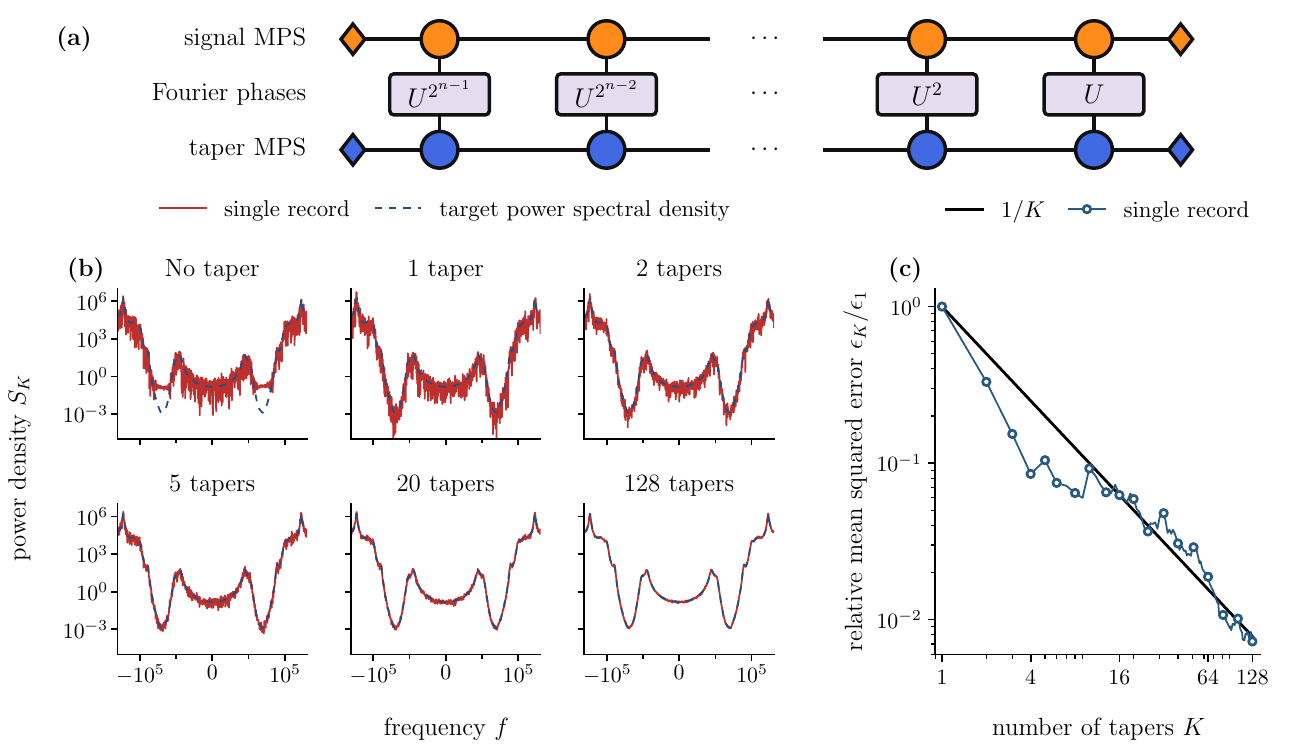}
\caption{Multitaper power estimates for a Gaussian process with $N=2^{50}$. (a) The inner product for one taper and one frequency. Each Fourier gate acts on one binary digit of the signal MPS (orange) before contraction with the taper MPS (blue). The base gate is $U=\operatorname{diag}(1,e^{-2\pi i f/N})$. (b) Red curves show estimates from a single record, and the dashed blue curve gives the target power spectral density $S(f)$ used to set the mode powers. Reading from left to right across each row, the first panel shows the rectangular (untapered) periodogram, corresponding to $NW = 0$. The remaining panels average the powers from the first 1, 2, 5, 20 and 128 DPSS tapers with $NW=128$, respectively. The frequency $f$ counts cycles across the record, and power density is reported per unit of $f$. (c) For the same record at $NW=128$, the blue curve shows the mean squared difference between $S_K(f)$ and $S(f)$ across the frequencies in (b), divided by its value for the principal taper alone, as a function of the number of tapers $K=1,\ldots,128$. The black line shows $1/K$ for comparison.}
\label{fig:variance1000}
\end{figure*}

\section{Multitaper spectral analysis for tensor networks}
\label{sec:application}
We now use the tapers constructed in Sec.~\ref{sec:construction} to estimate
the power spectrum of a signal represented as a tensor network.
The no-taper comparison uses the uniform window, the $W\to0$ limit
of the principal DPSS.  Here we choose $W>0$ and use tapers optimally
concentrated within the desired frequency band.
Multitaper analysis estimates spectral power by averaging results
from several well-concentrated DPSS tapers.  In conventional spectral
estimation, this provides a \emph{consistent} statistical estimate (converging with increasing spectral samples), reducing variance and limiting spectral leakage, at the
cost of smoothing over a chosen bandwidth \cite{thomson1982spectrum}.  Such
analysis is useful for spatial fields, including fluid-flow data, where
power at different wavenumbers reveals structure across length scales
\cite{geoga2018frequency,grainger2026spectral}.

For fields on grids too large to store densely, tensor networks can
offer storage that grows logarithmically, rather than linearly, with
the number of grid points when bond dimensions remain moderate.  In
fluid applications they have been used
to compress turbulent fields \cite{vonlarcher2019on,gourianov2022quantum,pisoni2026compression},
evolve flow fields while compressed \cite{peddinti2024quantum,pisoni2026compression},
and generate turbulence-like fields directly in tensor-train form
\cite{pisoni2026compression}.  This compression is problem dependent, and
measurements must also avoid expanding the field.

To perform multitaper spectral analysis on such a field, the tapers
must likewise be available as tensor networks.  Constructing each
length-$N$ DPSS as a dense vector would lose the storage advantage.
The MPS construction developed above supplies the multitaper family
without doing so, allowing selected spectral powers to be computed
by contracting the compressed field with compressed tapers.

To demonstrate MSA on a signal represented as a tensor network, we consider a synthetic problem where we analyze a single record drawn from a Gaussian process whose power spectrum is similar to the one in Ref.~\cite{karnik2022thomson}.
The signal is given by $g(t)=\sum_m a_m e^{2\pi i f_m t}$,
where $f_m=m/4$, so the signal repeats every four time units.
Given a target power spectral density $S(f)$, we draw
independent complex Gaussian amplitudes
\begin{equation}
    a_m=\sqrt{\frac{S(f_m)}{8}}(\xi_m+i\eta_m),
\end{equation}
where $\xi_m$ and $\eta_m$ are independent standard normal
random variables. Thus, each Fourier mode carries an expected
power $\mathbb{E}[|a_m|^2]=S(f_m)/4$, corresponding to the
frequency spacing of $1/4$. The periodic process has a discrete spectrum
with these mode powers, and $S(f)$ is the smooth target density.
A single draw of these amplitudes
determines the entire record. We observe it over $0\le t<1$,
taking $N=2^{50}$ samples at the midpoints $t_j=(j+1/2)/N$.
For each taper, $\Psi^{(\ell)}$, we compute the tapered Fourier transform of the signal,
\begin{equation}
 \hat{g}^{(\ell)}(f)=\frac{1}{\sqrt N}\sum_{j=0}^{N-1}
 \Psi_j^{(\ell)}\,g(t_j)e^{-2\pi i f t_j},
 \label{eq:application-amplitude}
\end{equation}
and estimate the spectral power, $S_K(f)$, by averaging the squared magnitudes over the first $K$ tapers,
\begin{equation}
 S_K(f)=\frac1K\sum_{\ell=0}^{K-1}|\hat{g}^{(\ell)}(f)|^2 .
 \label{eq:application-power}
\end{equation}
For a signal stored as an MPS with amplitudes $g(t_j)/\sqrt{N}$, the Fourier phase factors over the binary digits of $j$. Figure~\ref{fig:variance1000}(a) shows how we contract the signal MPS with the taper MPS, inserting a Fourier gate at each site so that the gates together supply the phase $e^{-2\pi i f j/N}$. Multiplying the overlap by the midpoint phase $e^{-\pi i f/N}$ gives $\hat{g}^{(\ell)}(f)$ in Eq.~\eqref{eq:application-amplitude}. Given a signal of bond dimension $r$ and a taper of bond dimension $\chi$, this contraction takes $O(nr\chi(r+\chi))$ arithmetic operations for one frequency on $n=\log_2 N$ sites, once the two states have been constructed.

For Fig.~\ref{fig:variance1000}(b), we construct one signal MPS with $n=50$ sites and contract it with up to $K=128$ DPSS tapers. Our signal MPS has bond dimension $r=512$. We use a common 640-node Gauss--Legendre rule for all tapers. After MPS compression~\cite{schollwock2011density}, the maximum taper bond dimension is 23. The principal taper captures the two deep troughs in the target power spectral density that spectral leakage obscures in the untapered estimate. The single-taper estimate still fluctuates appreciably between neighboring frequencies. Averaging over additional tapers substantially reduces the fluctuations in the estimated spectrum, as the progressively smoother curves in the bottom row illustrate. For Fig.~\ref{fig:variance1000}(c), we use the same record and hold $NW=128$ fixed. For each $K=1,\ldots,128$, we average the powers from the first $K$ tapers to obtain $S_K(f)$ at each frequency. We compare $S_K(f)$ with the target power spectral density $S(f)$ using the mean squared error
\begin{equation}
 \epsilon_K = \frac{1}{|\mathcal F|}\sum_{f\in\mathcal F}
 \bigl[S_K(f)-S(f)\bigr]^2,
 \label{eq:application-mse}
\end{equation}
where we average over the set, $\mathcal F$, of frequencies plotted in Fig.~\ref{fig:variance1000}(b). Figure~\ref{fig:variance1000}(c) shows that the relative mean squared error, $\epsilon_K/\epsilon_1$, tracks the $1/K$ line as we include more tapers in the average. When the spectrum varies little across the taper bandwidth, the individual power estimates have similar variances and are only weakly correlated~\cite{thomson1982spectrum,karnik2022thomson}. Averaging them therefore reduces the variance by roughly a factor of $K$, and this reduction carries over to the mean squared error when smoothing bias is small.

\section{Discussion}
Multitaper spectral analysis is particularly valuable when independent records are expensive to generate. By averaging the power estimates obtained from several tapers on the same record, it reduces the variance of the estimated spectrum~\cite{thomson1982spectrum}. As Karnik, Romberg, and Davenport observed, the cost of computing and storing many length-$N$ DPSS vectors can limit how many tapers are practical to use~\cite{karnik2022thomson}.

For signals already represented as tensor networks, our construction removes this dense-storage bottleneck. We build each taper directly as an MPS whose required bond dimension remains bounded as the grid is refined at fixed time--bandwidth product and accuracy. At each frequency of interest, we contract the same signal MPS with each taper, including the local Fourier phase factors, and average the squared magnitudes of the resulting amplitudes. In this way we applied 128 tapers to a single Gaussian record of $2^{50}$ samples in Fig.~\ref{fig:variance1000}.

One application is the estimation of spatial power spectra in fluid simulations. Tensor networks have been used both to represent turbulent velocity fields and to evolve flow fields in compressed form~\cite{gourianov2022quantum,peddinti2024quantum,pisoni2026compression}. A velocity profile from one such simulation can serve as a record for multitaper analysis. When the tapered power estimates are weakly correlated, averaging them reduces the number of independent flow realizations needed to reach a given variance at a chosen wavenumber. Once the tapers are available, each additional estimate at that wavenumber requires a single contraction with the stored velocity profile.

The same quadrature approach may extend to other families, including orthogonal polynomials, for which tensor-network constructions already exist~\cite{rodriguez2027approximation}. When a quadrature rule expresses a function as a short sum of terms with compact tensor representations, a bound on the quadrature error can guide the choice of bond dimension at a specified accuracy.

\begin{acknowledgments}
D.R. was supported by the Quantum Science Center (QSC), a National Quantum Information Science Research Center of the U.S. Department of Energy (DOE). L.C. acknowledges support by the Laboratory Directed Research and Development (LDRD) program of Los Alamos National Laboratory (LANL) under project number 20260043DR. A.S. was supported by the National Nuclear Security Administration of the U.S. Department of Energy at Los Alamos National Laboratory under Contract No. 89233218CNA000001.
\end{acknowledgments}

\section*{Use of artificial intelligence}
The authors used ChatGPT 5.6 Sol to assist with most of this work. They take full responsibility for the paper and its conclusions.

\onecolumngrid
\clearpage
\appendix

\section{Error bound proof}
\label{app:error}

We prove the error bound for a DPSS of order $\ell$ by first reducing
the normalized-state error to three estimates.  The subsequent
subsections derive, in order,
the pointwise and uniform quadrature-error bounds, an upper bound on the measure normalization, $M_\ell$, and a
lower bound on eigenvalue $\lambda_\ell$.  The final subsection combines these
ingredients.

Let $\Psi^{(\ell)}$ be a real, unit-normalized DPSS of order $\ell$.  Its centered
Fourier transform is
\begin{equation}
    \widehat{\Psi}^{(\ell)}(f)
    =
    \sum_{j=0}^{N-1}
    \Psi_j^{(\ell)}e^{-2\pi i[j-(N-1)/2]f}.
\end{equation}
Parity of the DPSS implies that this transform is real up to the
constant phase factor $(-i)^{\ell}$.  Using the all-root polynomial $P_{\ell}$ from
Eq.~\eqref{eq:Pk}, define
\begin{equation}
    H_{\ell}(f)
    =
    \frac{i^{\ell}\widehat{\Psi}^{(\ell)}(f)}{P_{\ell}(f)}.
    \label{eq:H-k}
\end{equation}
The apparent singularities at the roots of $P_{\ell}$ are removable.
The numerator and denominator have the same simple roots and the same
parity, so $H_{\ell}$ is smooth and even.  We choose the overall sign of
$\Psi^{(\ell)}$ such that $H_{\ell}$ is positive on the passband, and define
\begin{equation}
    M_{\ell}
    =
    \int_{-W}^{W}H_{\ell}(f)\,df,
    \qquad
    d\nu_{\ell}(f)
    =
    \frac{H_{\ell}(f)}{M_{\ell}}\,df.
    \label{eq:higher-measure-app}
\end{equation}

Equation~\eqref{eq:Cfourier} and the DPSS eigenvalue equation give
\begin{equation}
    \lambda_{\ell}\Psi_j^{(\ell)}
    =
    \int_{-W}^{W}
    \widehat{\Psi}^{(\ell)}(f)e^{i\pi Nfx_j}\,df.
    \label{eq:higher-reconstruction-app}
\end{equation}
Substituting
$\widehat{\Psi}^{(\ell)}=(-i)^{\ell}P_{\ell}H_{\ell}$ yields
\begin{equation}
    \lambda_{\ell}\Psi_j^{(\ell)}
    =
    (-i)^{\ell}
    \int_{-W}^{W}
    P_{\ell}(f)H_{\ell}(f)
    e^{i\pi Nfx_j}\,df.
\end{equation}
This expression is real because $H_{\ell}$ is even and pairing $f$ with $-f$
gives Eq.~\eqref{eq:real-frequency-pair}.  Therefore, the shape in
Eq.~\eqref{eq:multitaper-representation} satisfies
\begin{equation}
    \psi^{(\ell)}(x_j)
    =
    \frac{\lambda_{\ell}}{M_{\ell}}\Psi_j^{(\ell)},
    \qquad
    \norm{\psi^{(\ell)}}
    =
    \frac{\lambda_{\ell}}{M_{\ell}}.
    \label{eq:higher-shape-norm}
\end{equation}

Before normalizing $\psi_\chi^{(\ell)}$, we verify that it is nonzero.
Equations~\eqref{eq:psihat}, \eqref{eq:H-k-main}, and \eqref{eq:multitaper-quadrature} give
\begin{equation*}
    \bigl\langle\Psi^{(\ell)},\psi_\chi^{(\ell)}\bigr\rangle
    =\sum_{a=1}^{\chi} A_a P_\ell(f_a)^2 H_\ell(f_a)>0.
\end{equation*}
Indeed, $A_a$ and $H_\ell(f_a)$ are positive, and the $\chi>\ell$ distinct
nodes cannot all be roots of $P_\ell$. Thus
$\Psi_\chi^{(\ell)}=\psi_\chi^{(\ell)}/\norm{\psi_\chi^{(\ell)}}$ is well defined,
and the standard normalization inequality gives
\begin{equation}
    \norm{\Psi^{(\ell)}-\Psi_\chi^{(\ell)}}
    \leq
    2\frac{
        \norm{\psi^{(\ell)}-\psi_\chi^{(\ell)}}
    }{
        \norm{\psi^{(\ell)}}
    }.
    \label{eq:normalized-error-reduction-app}
\end{equation}
Thus, it is enough to upper-bound the unnormalized vector error and
lower-bound $\norm{\psi^{(\ell)}}$.  Equation~\eqref{eq:higher-shape-norm}
shows that the latter follows from an upper bound on $M_\ell$ and a
lower bound on $\lambda_\ell$.  The proof therefore requires three
ingredients: an upper bound on
$\norm{\psi^{(\ell)}-\psi_\chi^{(\ell)}}$, an upper bound on $M_\ell$,
and a lower bound on $\lambda_\ell$.  The following three subsections
establish these bounds separately before the final subsection combines
them.

\subsection{Quadrature-error bound}
\label{app:quadrature-bound}
\label{app:multitaper-error}

Our goal is to approximate the frequency integral in
Eq.~\eqref{eq:multitaper-representation} by a $\chi$-node Gaussian
rule for $d\nu_{\ell}$:
\begin{align*}
    \psi^{(\ell)}(x)
    &=
    (-i)^{\ell}
    \int_{-W}^{W}
    P_{\ell}(f)e^{i\pi Nxf}\,d\nu_{\ell}(f),
    \\
    \psi_\chi^{(\ell)}(x)
    &=
    (-i)^{\ell}
    \sum_{a=1}^{\chi}
    A_aP_{\ell}(f_a)e^{i\pi Nxf_a}.
\end{align*}
Here, $P_{\ell}$ is the polynomial that contains the $\ell$ passband
zeros of the DPSWF, while the exponential is the Fourier kernel that
reconstructs the DPSS samples.  We bound the difference between these
two expressions by expanding both factors.  First, write the root
polynomial as
\begin{equation}
    P_{\ell}(f)
    =
    \sum_{j=0}^{\ell}c_j\left(\frac{f}{W}\right)^j.
\end{equation}
Each coefficient is a sum of products of the dimensionless roots,
$f_r^{(\ell)}/W$.  Applying the triangle inequality to these sums gives
\begin{equation}
    \sum_{j=0}^{\ell}\abs{c_j}
    \leq
    \prod_{r=1}^{\ell}
    \left(1+\frac{\abs{f_r^{(\ell)}}}{W}\right)
    \leq
    2^{\ell}.
    \label{eq:Pk-coefficient-bound}
\end{equation}
The final inequality follows from
$\abs{f_r^{(\ell)}}/W<1$.  In addition, the parity relation,
$P_{\ell}(-f)=(-1)^{\ell}P_{\ell}(f)$, implies that $c_j=0$ unless
$j$ and $\ell$ have the same parity.

Using $\Gamma=\pi NW$, the exponential factor has the Taylor expansion
\begin{equation}
    (-i)^{\ell}e^{i\pi Nxf}
    =
    \sum_{q=0}^{\infty}
    (-i)^{\ell}i^q
    \frac{(\Gamma x)^q}{q!}
    \left(\frac{f}{W}\right)^q.
\end{equation}
Multiplying the term proportional to $c_j$ by the Taylor term of order
$q$ produces a monomial $(f/W)^{j+q}$.  The Gaussian rule is exact
through degree $2\chi-1$, so this term is reproduced exactly whenever
$j+q\leq2\chi-1$.

Parity removes additional terms.  Both the measure and the Gaussian
rule are symmetric about the origin, so odd monomials vanish in both
the exact integral and the quadrature sum.  Because every nonzero
$c_j$ has $j$ of the same parity as $\ell$, the monomial of degree
$j+q$ is odd precisely when $\ell+q$ is odd.

Now define the effective Taylor order,
\begin{equation}
    m=2\chi-\ell.
\end{equation}
If $q<m$, then for every $j\leq\ell$,
$j+q\leq\ell+(m-1)=2\chi-1$; hence all such terms are integrated
exactly.  At $q=m$, the term with $j=\ell$ has degree $2\chi$ and is
not covered by Gaussian exactness.  Moreover,
$\ell+m=2\chi$ is even, so parity does not force this term to vanish.
Thus $q=m$ is the first Taylor order that can contribute to the error.

It remains to bound the omitted tail.  The measure $d\nu_{\ell}$ is a
probability measure, and the positive Gaussian weights sum to one
because the rule integrates constants exactly.  Since
$\abs{f/W}\leq1$ throughout the passband, for every integer $r\geq0$,
\begin{equation*}
    \left|
        \int_{-W}^{W}
        \left(\frac{f}{W}\right)^r d\nu_{\ell}(f)
    \right|
    \leq1,
    \qquad
    \left|
        \sum_{a=1}^{\chi}A_a
        \left(\frac{f_a}{W}\right)^r
    \right|
    \leq1.
\end{equation*}
The difference between the exact and quadrature values of any such
monomial is therefore at most two.  Combining this factor of two with
Eq.~\eqref{eq:Pk-coefficient-bound} and the unit magnitude of
$(-i)^{\ell}i^q$ gives, for $m\geq1$,
\begin{align}
    \abs{\psi^{(\ell)}(x)-\psi_\chi^{(\ell)}(x)}
    &\leq
    2^{\ell+1}
    \sum_{q=m}^{\infty}
    \frac{(\Gamma\abs{x})^q}{q!}
    \\
    &\leq
    2^{\ell+1}e^{\Gamma\abs{x}}
    \frac{(\Gamma\abs{x})^m}{m!},
    \qquad \abs{x}\leq1.
    \label{eq:multitaper-pointwise-bound}
\end{align}
In the second line we used $(m+r)!\geq m!r!$ to bound the Taylor tail:
\begin{equation*}
    \sum_{q=m}^{\infty}\frac{(\Gamma\abs{x})^q}{q!}
    \leq
    \frac{(\Gamma\abs{x})^m}{m!}e^{\Gamma\abs{x}}
    \leq
    e^\Gamma\frac{\Gamma^m}{m!}.
\end{equation*}
Taking the supremum of
Eq.~\eqref{eq:multitaper-pointwise-bound} over $\abs{x}\leq1$
gives the required uniform bound,
\begin{equation}
    \sup_{\abs{x}\leq1}
    \abs{\psi^{(\ell)}(x)-\psi_\chi^{(\ell)}(x)}
    \leq
    2^{\ell+1}e^\Gamma\frac{\Gamma^m}{m!}.
    \label{eq:multitaper-uniform-bound-app}
\end{equation}
Sampling this uniform estimate on the $N$-point grid then gives the
required bound on the unnormalized vector error:
\begin{align}
    \norm{\psi^{(\ell)}-\psi_\chi^{(\ell)}}
    &\leq
    \sqrt N\sup_{\abs{x}\leq1}
    \abs{\psi^{(\ell)}(x)-\psi_\chi^{(\ell)}(x)}
    \notag\\
    &\leq
    2^{\ell+1}\sqrt N e^\Gamma\frac{\Gamma^m}{m!}.
    \label{eq:sampled-error-reduction-app}
\end{align}

\subsection{Measure-normalization bound}
\label{app:measure-bound}
\label{app:normalization}

We next bound the measure normalization, $M_\ell$.  This is the second
ingredient identified in Eq.~\eqref{eq:higher-shape-norm}; the
eigenvalue $\lambda_\ell$ is treated separately in the following
subsection.

Since
$\widehat{\Psi}^{(\ell)}$ vanishes at the $\ell$ roots of $P_{\ell}$, the quotient
in Eq.~\eqref{eq:H-k} is an order-$\ell$ divided difference multiplied by
$W^{\ell}$.  The mean-value theorem for divided differences gives
\begin{equation}
    \max_{\abs{f}\leq W}\abs{H_{\ell}(f)}
    \leq
    \frac{\Gamma^{\ell}}{\ell!}
    \sum_{j=0}^{N-1}
    \abs{\Psi_j^{(\ell)}}\abs{x_j}^{\ell}.
\end{equation}
Here we used
\begin{equation}
    \left|
        \frac{d^{\ell}}{df^{\ell}}
        \widehat{\Psi}^{(\ell)}(f)
    \right|
    \leq
    (\pi N)^{\ell}
    \sum_{j=0}^{N-1}
    \abs{\Psi_j^{(\ell)}}\abs{x_j}^{\ell}.
\end{equation}
Cauchy--Schwarz and the midpoint estimate give
\begin{equation}
    \sum_{j=0}^{N-1}
    \abs{\Psi_j^{(\ell)}}\abs{x_j}^{\ell}
    \leq
    \left(\sum_j\abs{x_j}^{2\ell}\right)^{1/2}
    \leq
    \sqrt{\frac{N}{2\ell+1}}.
\end{equation}
Consequently,
\begin{equation}
    M_{\ell}
    \leq
    2W\frac{\Gamma^{\ell}}{\ell!}
    \sqrt{\frac{N}{2\ell+1}}.
    \label{eq:measure-normalization-bound-app}
\end{equation}

\subsection{Concentration-eigenvalue bound}
\label{app:eigenvalue-bound}

The concentration eigenvalues are decreasing in $\ell$.  A standard
DPSS eigenvalue estimate gives
\begin{equation}
    \lambda_{\lfloor2NW\rfloor-1}
    \geq
    \frac12
\end{equation}
whenever $\lfloor2NW\rfloor\geq1$
\cite{zhu2017approximating,karnik2021improved}.  Therefore, throughout the standard multitaper
family
\begin{equation}
    0\leq \ell\leq\lfloor2NW\rfloor-1,
    \label{eq:multitaper-range-app}
\end{equation}
we obtain the first eigenvalue bound,
\begin{equation}
    \lambda_\ell\geq\frac12,
    \qquad
    2NW\geq1,
    \quad
    0\leq\ell\leq\lfloor2NW\rfloor-1.
    \label{eq:lambda-low-order-app}
\end{equation}

For completeness, if $2NW<1$, the multitaper family consists only of
the principal taper.  The Rayleigh quotient of the constant vector
gives
\begin{equation}
    \lambda_0
    \geq
    \frac{8NW}{\pi^2}
    =
    \frac{8\Gamma}{\pi^3}.
    \label{eq:lambda-small-gamma-app}
\end{equation}

\subsection{Combining the bounds}
\label{app:combine-bounds}

At this point the result is obtained by direct substitution.  For
$2NW\geq1$, inserting
Eqs.~\eqref{eq:higher-shape-norm},
\eqref{eq:normalized-error-reduction-app},
\eqref{eq:sampled-error-reduction-app},
\eqref{eq:measure-normalization-bound-app}, and
\eqref{eq:lambda-low-order-app} yields
\begin{equation}
    \norm{\Psi^{(\ell)}-\Psi_\chi^{(\ell)}}
    \leq
    \frac{
        2^{\ell+4}e^\Gamma\Gamma^{2\chi+1}
    }{
        \pi \ell!\sqrt{2\ell+1}(2\chi-\ell)!
    }.
    \label{eq:unified-low-order-bound}
\end{equation}
The factors of $\sqrt N$ cancel between the sampled quadrature error
and the measure-normalization bound.  For $2NW<1$, substituting
Eq.~\eqref{eq:lambda-small-gamma-app} with $\ell=0$ instead gives
\begin{equation}
    \norm{\Psi-\Psi_\chi}
    \leq
    \pi^2e^\Gamma
    \frac{\Gamma^{2\chi}}{(2\chi)!}.
\end{equation}

We finally extract the bond-dimension scaling.  For the family in
Eq.~\eqref{eq:multitaper-range-app}, $\ell=O(\Gamma)$, while
\begin{equation}
    \frac{(2\Gamma)^{\ell}}{\ell!}
    \leq
    e^{2\Gamma},
    \qquad
    \frac{\Gamma^m}{m!}
    \leq
    \left(\frac{e\Gamma}{m}\right)^m.
\end{equation}
Thus an effective order
\begin{equation}
    m
    =
    O\left(
        \Gamma+\log\frac{1}{\epsilon}
    \right)
\end{equation}
makes the right-hand side of
Eq.~\eqref{eq:unified-low-order-bound} at most $\epsilon$.
Since $m=2\chi-\ell$, for $0<\epsilon\leq1/2$ we obtain
\begin{equation}
    \chi
    =
    O\left(
        NW+\log\frac{1}{\epsilon}
    \right).
\end{equation}
The small-$\Gamma$ principal bound above gives the same conclusion
because $\Gamma<\pi/2$ in that case.
No additional constant is required in this notation because
$\log(1/\epsilon)\geq\log 2$ on the stated accuracy range. The condition $\chi>\ell$ preserves this scaling,
since $\ell=O(NW)$.

\section{Numerical taper construction}
\label{app:construction}

The error-bound analysis uses positivity, symmetry and polynomial exactness of
the Gaussian rule.  This appendix instead explains how its nodes and
weights can be obtained numerically without first constructing the
length-$N$ DPSS. The
calculation has three stages: determine the order-$\ell$ frequency
profile, evaluate the moments of $d\nu_{\ell}$, and convert those
moments into a small Jacobi eigenproblem.

First, $\widehat{\Psi}^{(\ell)}(f)$ is obtained by selecting the
order-$\ell$ solution of the finite-$N$ differential eigenproblem
\eqref{eq:DPSWF-ODE}.  Its parity supplies a condition at the origin,
\begin{equation*}
    \left(\widehat{\Psi}^{(\ell)}\right)'(0)=0
    \quad (\ell\ \text{even}),
    \qquad
    \widehat{\Psi}^{(\ell)}(0)=0
    \quad (\ell\ \text{odd}),
\end{equation*}
and the solution is regular at the passband endpoints.  Numerically,
the passband may be rescaled to a fixed interval and this scalar,
second-order differential eigenproblem in the single variable, $f$,
solved by a spectral Galerkin or collocation method.

Next, locate the $\ell$ passband roots of
$\widehat{\Psi}^{(\ell)}$, and form $P_{\ell}$ and $H_{\ell}$ from
Eqs.~\eqref{eq:Pk} and \eqref{eq:H-k}.  The overall scale of
$\widehat{\Psi}^{(\ell)}$ is immaterial because it cancels when
$H_{\ell}$ is normalized to form $d\nu_{\ell}$.  For $\ell=0$, there
are no roots to locate: $P_0=1$ and
$H_0=\widehat{\Psi}^{(0)}$ after fixing its sign.

The first $2\chi$ moments of the measure are
\begin{equation}
    \mu_r
    =
    \int_{-W}^{W}f^r\,d\nu_{\ell}(f)
    =
    \frac{
        \displaystyle
        \int_{-W}^{W}f^rH_{\ell}(f)\,df
    }{
        \displaystyle
        \int_{-W}^{W}H_{\ell}(f)\,df
    },
    \qquad
    r=0,\ldots,2\chi-1.
    \label{eq:numerical-moments}
\end{equation}
These are scalar integrals over the passband.  Since $H_{\ell}$ is
even, every odd moment vanishes, so only $\chi$ nonzero moments need to
be evaluated.  Thus the construction uses $O(\chi)$ scalar integrals
rather than constructing $O(N)$ amplitudes.

Analytically, $H_{\ell}$ is smooth because each zero in its denominator
is also a zero of its numerator.  In a numerical implementation, one
should avoid dividing two nearly vanishing quantities near a root.
Instead, $H_{\ell}$ can be evaluated using the corresponding removable
limit or divided difference, and the moment integrals can be split at
the roots.

Finally, the moments determine the Gaussian nodes and weights.  They
give the monomial inner products
\begin{equation*}
    \int_{-W}^{W}f^jf^k\,d\nu_{\ell}(f)=\mu_{j+k},
\end{equation*}
from which one generates orthonormal polynomials $p_0,p_1,\ldots$
satisfying
\begin{equation*}
    \int_{-W}^{W}p_j(f)p_k(f)\,d\nu_{\ell}(f)=\delta_{jk}.
\end{equation*}
Here, $\delta_{jk}$ is the Kronecker delta.  These polynomials obey the
three-term recurrence
\begin{equation}
    fp_j(f)
    =
    \beta_{j+1}p_{j+1}(f)
    +
    \alpha_jp_j(f)
    +
    \beta_jp_{j-1}(f),
    \qquad
    \beta_j>0\quad(j\geq1),
    \label{eq:three-term}
\end{equation}
with $p_{-1}=0$ and $p_0=1$ because $d\nu_{\ell}$ is a probability
measure.

The recurrence coefficients form a symmetric $\chi\times\chi$ Jacobi
matrix with diagonal entries, $\alpha_0,\ldots,\alpha_{\chi-1}$, and
adjacent off-diagonal entries, $\beta_1,\ldots,\beta_{\chi-1}$.  Its
eigenvalues are the Gaussian nodes, $f_a$.  If $v^{(a)}$ is the
normalized eigenvector associated with $f_a$, with components indexed
from zero, then the corresponding weight is
\begin{equation}
    A_a
    =
    \abs{v^{(a)}_0}^2.
\end{equation}
Evenness of $d\nu_{\ell}$ gives $\alpha_j=0$, so the nodes occur in
pairs $\pm f_a$ with equal weights; for odd $\chi$, one node lies at
the origin.

Substituting these nodes and weights into
Eq.~\eqref{eq:multitaper-quadrature} gives
$\psi_\chi^{(\ell)}$.  Pairing $f_a$ with $-f_a$ converts the result
into an explicitly real sine or cosine sum, whose exact MPS form is
described in Sec.~\ref{sec:MPS}.  It is worth noting that the
differential-equation
discretization and moment-integration errors should be checked
separately from the analytical quadrature error by increasing the
corresponding numerical resolutions until the nodes, weights, and
final state have converged.

\section{MPS details}

This appendix supplies the remaining details of the MPS construction.
The first subsection gives explicit bond-two tensors for a single sine
or cosine mode.  The second extends the construction from $N=2^n$ to
arbitrary sequence lengths by combining it with an exact zero-padding
MPS.

\subsection{MPS tensors}
\label{app:MPSdetails}

Define the real two-dimensional rotation matrix
\begin{equation}
    R(\theta)
    =
    \begin{pmatrix}
        \cos\theta & -\sin\theta\\
        \sin\theta & \cos\theta
    \end{pmatrix}.
    \label{eq:rotation-matrix}
\end{equation}
Rotations in the same plane add their angles,
\begin{equation}
    R(\theta_1)R(\theta_2)
    =
    R(\theta_1+\theta_2).
\end{equation}
This identity lets us decompose a rotation into factors controlled by
the individual bits of the sample index.  For $N=2^n$, substituting the
binary expansion in Eq.~\eqref{eq:binary} into the centered coordinate,
$x_j=[2j-(N-1)]/N$, gives
\begin{equation}
    x_j
    =
    \sum_{s=0}^{n-1}
    2^{-s}\left(b_s-\frac12\right).
    \label{eq:bitwise-centered-coordinate}
\end{equation}
Therefore, a rotation through the full angle, $\alpha x_j$, factors as
\begin{equation}
    R(\alpha x_j)
    =
    \prod_{s=0}^{n-1}
    R\!\left[
        \alpha2^{-s}
        \left(b_s-\frac12\right)
    \right].
    \label{eq:bitwise-rotation-factorization}
\end{equation}
Each factor depends on only one bit.  We can consequently use it as an
MPS tensor by defining
\begin{equation}
    M_s^{(b)}
    =
    R\!\left[
        \alpha2^{-s}
        \left(b-\frac12\right)
    \right],
    \qquad
    b\in\{0,1\}.
\end{equation}

Let
\begin{equation}
    e_1=
    \begin{pmatrix}
        1\\0
    \end{pmatrix},
    \qquad
    e_2=
    \begin{pmatrix}
        0\\1
    \end{pmatrix}.
\end{equation}
Choosing $v_L=e_1^T$ and $v_R=e_1$ selects the upper-left entry of
$R(\alpha x_j)$, so
\begin{equation}
    v_L
    M_0^{(b_0)}
    \cdots
    M_{n-1}^{(b_{n-1})}
    v_R
    =
    \cos(\alpha x_j).
\end{equation}

A sine uses the same local tensors.  Choosing $v_L=e_2^T$ and
$v_R=e_1$ instead selects the lower-left entry and gives
\begin{equation}
    v_L
    M_0^{(b_0)}
    \cdots
    M_{n-1}^{(b_{n-1})}
    v_R
    =
    \sin(\alpha x_j).
\end{equation}
Thus both sine and cosine modes have exact MPS representations with
bond dimension two.  Their coefficients, including negative
coefficients arising in the higher-taper construction, can be
absorbed into the boundary vectors.

For a constant mode, the local tensors reduce to the scalars
\begin{equation}
    M_s^{(0)}=M_s^{(1)}=1.
\end{equation}

A finite linear combination of MPSs can be represented with bond
dimension no larger than the sum of their individual bond
dimensions.  Consequently, $q$ cosine or sine modes require bond
dimension at most $2q$, while $q$ cosine modes together with a
constant require bond dimension at most $2q+1$.

\subsection{Arbitrary sequence lengths}
\label{app:padding}

The main MPS construction was written for $N=2^n$.
For other lengths $N$, define
\begin{equation}
    p
    =
    \left\lceil
        \log_2N
    \right\rceil,
    \qquad
    M=2^p.
\end{equation}
We extend the analytic trigonometric approximation to the $M$ binary
indices and multiply it by the threshold function
\begin{equation}
    h_j
    =
    \begin{cases}
        1, & j<N,\\
        0, & j\geq N.
    \end{cases}
    \label{eq:threshold}
\end{equation}
The first $N$ entries are therefore unchanged and the remaining
entries are zero.

To see that $h$ has bond dimension two, write the $p$-bit binary
expansions of $N$ and $j$ in most-significant-first order as
\begin{equation}
    N=(\eta_0\eta_1\cdots\eta_{p-1})_2,
    \qquad
    j=(b_0b_1\cdots b_{p-1})_2.
\end{equation}
A two-state virtual index records whether the bits read so far are
still equal to the corresponding prefix of $N$, or are already
strictly smaller.  A prefix that becomes larger is mapped to zero.
With row-state ordering $(E,L)$, the local matrices may be chosen as
\begin{align}
    \eta_s=0:\qquad
    T_s^{(0)}
    &=
    \begin{pmatrix}
        1&0\\
        0&1
    \end{pmatrix},
    &
    T_s^{(1)}
    &=
    \begin{pmatrix}
        0&0\\
        0&1
    \end{pmatrix},
    \\
    \eta_s=1:\qquad
    T_s^{(0)}
    &=
    \begin{pmatrix}
        0&1\\
        0&1
    \end{pmatrix},
    &
    T_s^{(1)}
    &=
    \begin{pmatrix}
        1&0\\
        0&1
    \end{pmatrix}.
\end{align}
Using
\begin{equation}
    v_L=(1,0),
    \qquad
    v_R=
    \begin{pmatrix}
        0\\1
    \end{pmatrix},
\end{equation}
the contraction equals one precisely when the binary integer is
strictly smaller than $N$.  Thus
\begin{equation}
    \operatorname{rank}_{\rm MPS}(h)\leq2.
\end{equation}

The elementwise product of two MPSs can be represented by tensor
products of their virtual matrices, so multiplying a bond-dimension
$\chi$ trigonometric MPS by $h$ gives bond dimension at most $2\chi$.
Therefore zero padding changes the bond dimension by only a constant
factor and leaves all asymptotic scaling statements unchanged.

\clearpage
\twocolumngrid

\end{document}